\documentclass[10pt,cameraready]{ieeeconf}
\usepackage{booktabs}
\title{When Does Encoder Depth Improve Speech Deepfake Detection? A Study Across Neural Audio Codecs and Bitrates}
\addauthor{Yuheng Zhang}{1,*}
\addauthor{Yuxuan Zhou}{1,*}
\addauthor{Xinshuai Guo}{1}
\addauthor{Tianchi Xu}{1}
\addauthor{Fan Mo}{2}
\addauthor{Shu-Tao Xia}{1,corr}
\addaffiliation{1}{Tsinghua University}
\addaffiliation{2}{Huawei Technologies}

\newcommand{\preprintauthorroles}{%
  \par\vspace{4pt}%
  \begingroup\centering\small
  \textsuperscript{*}Yuheng Zhang and Yuxuan Zhou contributed equally to this work and share first authorship.\par
  \textsuperscript{\textdagger}Corresponding author: Shu-Tao Xia.\par
  \endgroup
}
\makeatletter
\protected\def\ieeeconf@affiliationmark@corr{\textdagger}
\apptocmd{\ieeeconf@printaffiliations}{\preprintauthorroles}{}{\PackageError{preprint}{Cannot add author notes}{Check the ieeeconf class version.}}
\makeatother

\begin{document}
\maketitle
\begin{abstract}
Truncating a pretrained speech encoder reduces inference cost in speech deepfake detection, but its impact on robustness to neural audio coding remains unclear. We investigate this trade-off by truncating a frozen WavLM Large encoder at different depths and training a separate attentive statistics pooling head for each. Retaining the first third of the encoder reduces median inference latency by 46\% and achieves a mean equal error rate (EER) of 4.47\% on the ASVspoof 2021 deepfake benchmark. Through paired evaluations of the same utterances, we find that increasing encoder depth reduces EER under EnCodec but increases it under Descript Audio Codec at 6 kb/s. Doubling the EnCodec bitrate reverses the EER ranking between the two depths, while the deeper detector consistently produces fewer false alarms at the original decision thresholds.
\end{abstract}

\section{Introduction}
Consider two copies of a genuine recording, one as captured and one decoded after transmission. Both contain the same words in the same voice. Yet a detector that accepts the first recording may flag the second as synthetic. Would running more layers of a speech encoder make that decision more reliable?

This question matters for detectors built on pretrained encoders such as WavLM~\cite{wavlm}. Freezing the encoder reduces the number of parameters updated during training, but at inference, each incoming recording still incurs the computational cost of every retained layer. Intermediate representations already support accurate spoof detection~\cite{lee,kheir}, so truncation offers a direct way to save computation. An evaluation on unaltered recordings, however, can overlook a benefit that appears only after transmission.

\begin{figure}[t]
\centering
\includegraphics[width=\columnwidth]{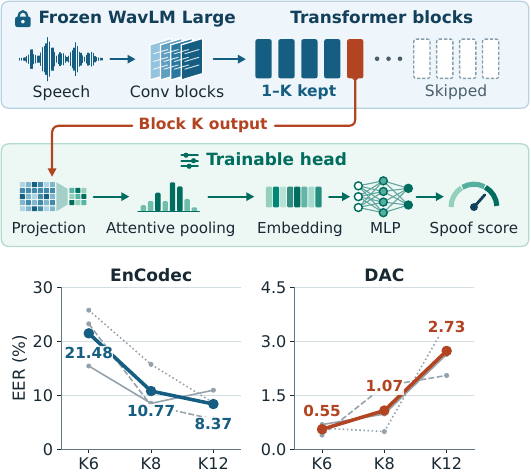}
\caption{\textit{Top.} Overview of our model architecture used in the experiment. The frozen WavLM Large encoder stops at Transformer block $K$. The trainable head pools only that block's output to score each version of an utterance separately. \textit{Bottom.} At 6~kb/s, increasing $K$ lowers the mean equal error rate (EER) for EnCodec but raises it for Descript Audio Codec (DAC). Thick lines show means across runs and thin lines show individual runs. The vertical scales differ.}
\label{fig:cross}
\end{figure}

Figure~\ref{fig:cross} shows that the same change in depth can help under one codec and hurt under another. Processing each recording through both paths keeps speakers, synthesis methods, and source recordings fixed.

A second question arises when a detector must act on its score. Neural coding can make genuine speech resemble synthetic speech to a classifier~\cite{seo,kim}. If both classes simply move together along the score axis, moving the threshold with them can recover the original decisions. Conversely, if genuine speech shifts into the score range occupied by spoofs, the same adjustment may allow many spoofs to pass undetected. These possibilities call for different remedies.

We study both questions with a detector that pools the output of a single, fixed WavLM layer. We first establish how much inference time truncation saves and what gains a more elaborate classifier provides at a low false alarm rate. We then estimate how codec choice and bitrate change the benefit of additional depth. Finally, we follow paired recordings from encoder features to decisions to determine when threshold adjustment can recover useful discrimination. This analysis reveals conditions in which extra computation protects genuine speech even as the equal error rate rises.

\section{Related work}
\subsection{Encoder depth and inference cost}
Speech deepfake detectors range from compact waveform models such as AASIST~\cite{aasist} and Rawformer~\cite{rawformer} to systems built on pretrained speech encoders~\cite{tak}. For the latter, inference cost depends on the backbone~\cite{raptor} and the deepest layer used. Stourbe et al.~\cite{stourbe} compared several WavLM back ends, while Pan et al.~\cite{panmerge} used attention to combine layers. Any mixture that includes the final layer still requires a full encoder pass.

Layer-wise analyses show that earlier layers already capture synthesis artifacts~\cite{lee,kheir}. Pascu et al.~\cite{pascu} exploited this finding by truncating wav2vec~2.0 for on-device detection. How early a detector can stop depends in part on which cues survive transmission.

\subsection{Layer choice under acoustic distortion}
In singing-voice deepfake detection, Hurt and Yang~\cite{hurt} found that reverberation narrowed the gap between upper and middle layers in XEUS, while shallower layers became preferable in XLS-R. For speech, Seo et al.~\cite{seo} showed that neural coding can shift genuine embeddings toward the spoof cluster. Kim et al.~\cite{kim} found that low-rate EnCodec and DAC disproportionately increased errors on genuine speech. We compare shallow and deep detectors on matched utterances to test whether changing the codec or its bitrate can reverse their EER ranking.

\subsection{Detection at fixed thresholds}
Wang et al.~\cite{asv5eval} distinguish between the minimum detection cost and the cost at a fixed threshold. As Firc et al.~\cite{fircdeploy} point out, low EERs under different conditions can require different thresholds. We ask whether the deeper detector still raises fewer false alarms at the original thresholds when the EER ranking reverses. To separate threshold mismatch from lost discrimination, we estimate the highest detection rate attainable on each channel under a common limit on false alarms.

\section{Detection with truncated WavLM}
We retain the convolutional front end and the first $K$ Transformer blocks of WavLM Large. The detector stops at block $K$ for every input and passes only that block's output to the classifier. All retained encoder weights are frozen. We name detectors by their executed depth. K8, our representative configuration, retains the first third of the encoder. Each depth has a separately trained head, so comparisons measure the performance attainable with that representation and head architecture.

The head projects the frames and applies attentive statistics pooling~\cite{asp}. A small network uses each projected frame together with utterance statistics to assign a temporal weight to each feature channel. The weights sum to one over valid frames. A projection of the weighted means and standard deviations yields an utterance embedding. A binary classifier scores it by subtracting the genuine logit from the spoof logit. We flag speech as synthetic when this score reaches the detector's development threshold. Thus truncation reduces the computation per recording, while the pooling head keeps the trainable parameter count independent of depth.

\section{Experimental setup}
\subsection{Training and comparisons}
We train on the ASVspoof 2019 logical access (LA19) training split~\cite{la}. During training, each utterance is kept clean or augmented with additive noise from FSD50K~\cite{fsd}, MP3 compression, or a short deletion with equal probability. We reserve neural coding and reverberation for evaluation. We select each checkpoint by mean EER on the four corresponding LA19 development conditions. From their pooled development scores we set a threshold at a false positive rate (FPR) of at most 1\%. Each detector keeps this threshold across all test sets and channels.

We keep the pooling architecture fixed across depths. At K8 we also train an ECAPA-TDNN-style head~\cite{ecapa} with a different learning rate and a pooling head on clean speech alone. A full-depth multi-head factorized attention (MHFA) head~\cite{mhfa} provides an additional baseline. Only the pooling family enters the controlled depth comparison.

\subsection{Implementation and test populations}
We use five-second windows at 16~kHz, selected randomly during training and centrally for evaluation. The initial sweep covers depths 1--6, 8, 10, 12, 16, and 24 at three seeds. The supplementary material provides the optimizer settings, network dimensions, and coverage of additional runs.

Because initial results on several target sets informed our extended depth sweep and seed-replication choices, comparisons on LA19 evaluation speech, the ASVspoof 2021 LA and DF evaluation partitions~\cite{df} (LA21 and DF21), and the available LibriSeVoc collection~\cite{libri} (LSV) should be regarded as exploratory. We fixed the protocol and checkpoints before scoring the normalized Fake-or-Real test split~\cite{for} (FoR). This split tests transfer to a new population independently of downstream model selection.

\begin{table}[t]
\centering
\caption{Frozen WavLM on DF21. Parameters in millions, median latency in ms per five-second clip. }
\label{tab:systems}
\begin{tabular*}{\columnwidth}{@{\extracolsep{\fill}}lrrrr@{}}
\toprule
Detector & Total & Trainable & Time & EER (\%) $\downarrow$\\
\midrule
K24 MHFA & 317.18 & 1.72 & 20.80 & 5.47\\
K8 ECAPA & 127.59 & 13.68 & 16.22 & 5.00\\
\midrule
K24 pooling & 316.16 & 0.71 & 21.37 & 7.62\\
K12 pooling & 165.00 & 0.71 & 14.00 & 5.23\\
K6 pooling & 89.42 & 0.71 & 10.18 & 5.04\\
K8 pooling (ours) & 114.61 & 0.71 & 11.58 & \textbf{4.47}\\
\bottomrule
\end{tabular*}
\end{table}

\subsection{Paired channels and inference cost}
We select 2,048 LA19 evaluation recordings, evenly split by class, covering 67 speaker labels and attacks A07--A19. Each detector receives the same versions of each utterance. We vary the bitrate of EnCodec~\cite{encodec} and DAC~\cite{dac} and include a resampling-only control for the 24~kHz EnCodec path. DAC operates at 16~kHz. Other conditions include measured room impulse responses (RIRs)~\cite{rir}, simulated reverberation, telephone bandwidth, and conventional codecs. Matching nominal bitrates leaves differences in bandwidth and reconstruction quality, so the codec comparisons concern complete signal paths.

We time single five-second inputs in FP32 on an NVIDIA RTX 3090. Median forward latency and peak allocated memory cover normalization, encoding, and classification, excluding file decoding and host-to-device transfers.

\setcounter{topnumber}{1}
\begin{table*}[t]
\centering
\caption{Frozen WavLM across three training runs (mean $\pm$ sample standard deviation, \%). Bold marks the best mean per column. }
\label{tab:datasets}
\begin{tabular*}{\textwidth}{@{\extracolsep{\fill}}lcccccc@{}}
\toprule
\multicolumn{1}{@{}l}{\textit{Frozen WavLM}} & \multicolumn{5}{c}{Equal error rate $\downarrow$}\\
\cmidrule(lr){2-6}\cmidrule(l){7-7}
Detector & LA19 & LA21 & DF21 & LSV & FoR \\
\midrule
K6 pooling & $\mathbf{0.25}\pm0.04$ & $3.46\pm0.45$ & $5.04\pm0.26$ & $\mathbf{3.40}\pm0.38$ & $\mathbf{4.91}\pm0.74$ \\
K8 pooling (ours) & $0.31\pm0.14$ & $3.39\pm1.18$ & $\mathbf{4.47}\pm0.30$ & $3.49\pm0.28$ & $5.46\pm1.20$ \\
K12 pooling & $0.87\pm0.23$ & $5.34\pm1.56$ & $5.23\pm0.37$ & $8.07\pm0.30$ & $5.73\pm1.67$ \\
K8 ECAPA & $0.42\pm0.03$ & $\mathbf{3.26}\pm0.52$ & $5.00\pm0.47$ & $5.49\pm0.56$ & $9.52\pm4.42$ \\
\bottomrule
\end{tabular*}
\end{table*}

\subsection{Estimating changes in discrimination}
We estimate EER at the interpolated point where the false positive and false negative rates are equal on each receiver operating characteristic (ROC) curve. For depths $k$ and $r$, let $\Delta_c=E_{k,c}-E_{r,c}$ denote the difference in EER on channel $c$, in percentage points (pp). Our depth-by-channel interaction is $\Delta_a-\Delta_b$. Subtracting each detector's clean EER before forming this contrast gives the same result. A reversal requires opposite signs for the two channel-specific differences.

We average differences over paired runs. Pointwise 95\% confidence intervals (CIs) use 2,000 paired bootstrap draws over speaker labels, stratified by source on DF21. Each draw preserves all channels, models, and training runs for a sampled label. The intervals describe test-sample uncertainty conditional on the fitted models. They exclude variation from retraining and exploratory selection.

\section{Results and analysis}
\subsection{How much computation can we remove?}
\begin{figure}[t]
\centering
\includegraphics[width=\columnwidth]{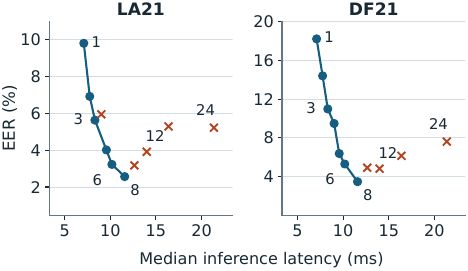}
\caption{Latency and EER in the exploratory depth sweep. Labels give the number of executed blocks. Circles trace the observed Pareto frontier. For each cross, a faster detector also has lower EER.}
\label{fig:front}
\end{figure}

K8 lies on both observed latency--EER frontiers (Fig.~\ref{fig:front}). Truncating K24 to K8 reduces median latency from 21.37 to 11.58~ms (46\%), cuts peak memory by 59\%, and lowers DF21 EER from 7.62\% to 4.47\% (Table~\ref{tab:systems}). Both heads have 0.71 million trainable parameters. Across three runs, K8 has the lowest mean DF21 EER among the four frozen configurations in Table~\ref{tab:datasets} ($4.47\pm0.30\%$).

\begin{table}[t]
\centering
\renewcommand{\arraystretch}{1.04}
\caption{Performance comparison with existing speech deepfake detection methods on ASVspoof (EER, \%). Although primarily designed to investigate the effect of encoder depth, our lightweight detector achieves competitive performance on both ASVspoof 2021 tracks.}
\label{tab:baselines}
\begin{tabular*}{\columnwidth}{@{\extracolsep{\fill}}lrrr@{}}
\toprule
Detector & LA19 & LA21 & DF21\\
\midrule
\multicolumn{4}{@{}l}{\textit{Archived baselines, one run per test set}}\\
AASIST~\cite{aasist} & 2.62 & 9.69 & 15.27\\
SE-Rawformer~\cite{rawformer} & 8.12 & 9.17 & 24.21\\
Ren et al.~\cite{ren} & 2.21 & 15.64 & 27.32\\
ALLM4ADD~\cite{gu} & 2.64 & 13.06 & 20.79\\
WavLM + MLP & 3.37 & 9.94 & 7.43\\
WavLM + MHFA~\cite{stourbe} & 1.06 & 11.96 & 8.43\\
\midrule
\multicolumn{4}{@{}l}{\textit{Truncated WavLM, three-run means (Table~\ref{tab:datasets})}}\\
K6 pooling & 0.25 & 3.46 & 5.04\\
\textbf{K8 pooling (ours)} & 0.31 & 3.39 & 4.47\\
\bottomrule
\end{tabular*}
\end{table}

K6 and K8 have lower mean EER on both 2021 tracks than each of the five archived baselines (Table~\ref{tab:baselines}). The waveform models use far fewer parameters. Differences in training and severe quantization in some archived clips preclude attributing these gaps to architecture alone. Table~S15 reports published results, including Wu et al.~\cite{wu}. Our fully fine-tuned XLS-R runs with AASIST~\cite{tak} and Conformer~\cite{rosello} achieve lower DF21 EERs (1.19\% and 1.75\%) but update over 315 million parameters compared with 0.71 million for K8 pooling.

\textit{Does the preferred depth survive retraining?}
On DF21, K8 achieved a lower EER than K6, with a mean difference of -0.57 percentage points. The LA21 gap is smaller, and K6 has lower mean EER on the held-out FoR split (Table~\ref{tab:datasets}).

\subsection{Where does classifier capacity matter?}
K8 pooling and ECAPA have approximate mean DF21 EERs, yet their mean TPRs over 0--1\% FPR are 13.7\% and 52.2\%, respectively. K12 pooling approaches ECAPA in this region at lower latency despite its higher EER.

If more than 1\% of genuine scores exceed the median spoof score, a threshold limiting FPR to 1\% must miss at least half the spoofs. This occurs in two K8 pooling runs and no ECAPA runs at K8. Most such genuine scores come from VCC2018 (Table~S20), limiting generalization. At K6, ECAPA also improves low-FPR detection despite higher EER in every run (Table~S14).

\begin{figure*}[t]
\centering
\includegraphics[width=.97\textwidth]{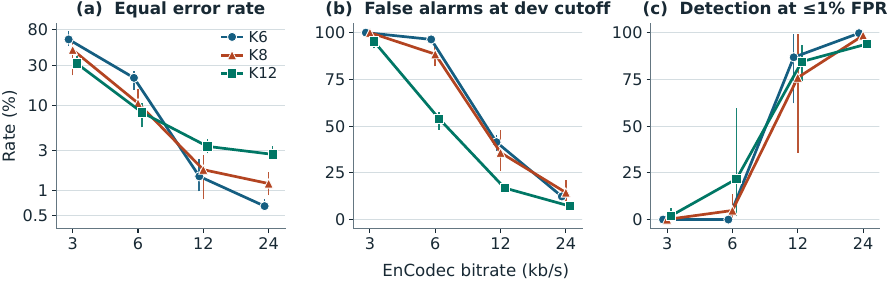}
\caption{One bitrate sweep answers three questions. (a) Which depth separates the classes better at equal error? (b) How many genuine recordings trigger an alarm at the original threshold? (c) How many spoofs could be detected if the threshold were chosen on that channel at an FPR of at most 1\%? Points show means and vertical lines span the training runs. Only (a) uses a logarithmic vertical scale.}
\label{fig:rates}
\end{figure*}

\subsection{When does additional depth help?}
\begin{table}[t]
\centering
\caption{Mean EER (\%) for matched versions of LA19 utterances. The first three columns use attentive pooling. E8 uses ECAPA at K8. Clean refers to the same subset as every other row. Codec rates are in kb/s.}
\label{tab:paired}
\begin{tabular*}{\columnwidth}{@{\extracolsep{\fill}}lrrrr@{}}
\toprule
Condition & K6 & K8 & K12 & E8\\
\midrule
Clean & 0.33 & 0.29 & 1.17 & 0.29\\
Resampling only & 0.33 & 0.33 & 1.43 & 0.33\\
Measured room & 7.49 & 7.78 & 5.92 & 12.50\\
\midrule
EnCodec 3 & 61.26 & 46.16 & 31.80 & 53.52\\
EnCodec 6 & 21.48 & 10.77 & 8.37 & 14.10\\
EnCodec 12 & 1.46 & 1.76 & 3.32 & 1.92\\
EnCodec 24 & 0.65 & 1.20 & 2.67 & 1.07\\
DAC 3 & 23.93 & 25.88 & 20.54 & 16.15\\
DAC 6 & 0.55 & 1.07 & 2.73 & 0.85\\
\bottomrule
\end{tabular*}
\end{table}

\textit{The value of two more blocks.}
Moving from K6 to K8 costs an extra 1.40~ms per utterance. On the clean paired set, the two detectors have nearly identical EERs. After EnCodec at 6~kb/s, that extra computation nearly halves the EER. After DAC at the same nominal rate, the mean error rises slightly (Table~\ref{tab:paired}). The smaller DAC difference changes sign in one run. The contrast between the two paths, however, favors additional depth under EnCodec in every run (Table~S9).

The reversal is clearest when we compare K12 with K6. Increasing depth reduces EER by 13.12~pp under EnCodec and raises it by 2.18~pp under DAC. The resulting interaction is $-15.30$~pp $[-18.06, -12.29]$. Both within-codec differences retain their signs across training runs. The deeper detector starts with higher clean error, which could explain part of its disadvantage on DAC. Even after subtracting each detector's clean error, DAC adds 1.33~pp $[0.72, 1.77]$ more error to the deeper detector.

\textit{Could the result come from resampling or one attack?}
Resampling alone changes K8 EER very little. The sample-rate conversion surrounding EnCodec is therefore insufficient on its own to explain the large performance degradation. Removing each spoofing attack in turn also preserves the direction of both depth comparisons (Table~S10). No single attack is necessary for the reversal. 

\textit{A reversal within one codec.}
Within EnCodec, the model and resampling path stay fixed. Raising the bitrate from 6 to 12~kb/s restores K6's EER advantage over K12 in every run (Fig.~\ref{fig:rates}a). With the original score orientation, K6 has a mean EER above 50\% at 3~kb/s and the lowest mean EER of the three depths at 24~kb/s. Under DAC at 3~kb/s, the K12 versus K6 ordering varies across runs.

\textit{Other distortions favor different depths.}
Under measured RIRs, K12 improves over both shallower detectors, while K8 offers little benefit over K6. Increasing the decay time in a fixed room geometry raises EER for all three depths. The deeper detector retains the lowest mean error throughout the simulated range, but even its EER exceeds 25\% for the longest decay (Table~S7).

The effect also depends on which layers we compare. Going from K3 to K6 reduces the excess error due to reverberation but increases it under EnCodec at 6~kb/s (Table~S9). Local peaks are less stable. The error increase from K3 to K4 under EnCodec repeats across runs, but the worst neighboring depth shifts between K4 and K5 (Table~S8). For a given input, the frozen features at any one depth are identical across runs. The variation across runs reflects how the heads use those features. The full sweep is nonmonotonic. K1 detects 83.98\% of spoofs at an FPR of at most 1\% under EnCodec at 6~kb/s, yet its DF21 EER reaches 18.20\% (Tables~S1 and S19). This single run warrants replication. K8 keeps mean EER below 1\% on MP3, AAC, and Opus. Their higher bitrates confound the effects of codec family and rate.

\setcounter{topnumber}{2}
\subsection{Why does genuine speech trigger false alarms?}
\begin{figure}[t]
\centering
\includegraphics[width=\columnwidth]{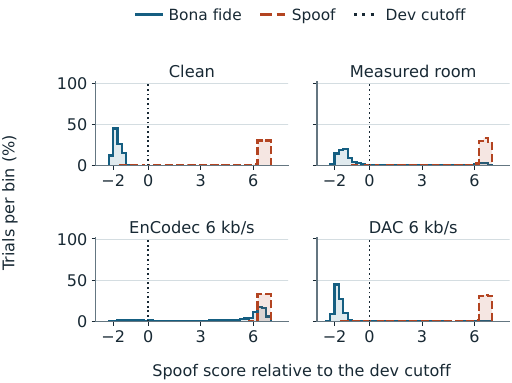}
\caption{K8 scores relative to each fitted detector's development threshold. A genuine recording to the right of zero is a false alarm. Histograms are normalized within each class and averaged over runs.}
\label{fig:margins}
\end{figure}

\begin{table}[t]
\centering
\caption{K8 pooling on paired recordings. B and S denote mean cosine drift for genuine (bona fide) and spoof speech. Gap is the cosine distance between class centroids after pooling. FPR and false negative rate (FNR) use the development threshold.}
\label{tab:drift}
\begin{tabular*}{\columnwidth}{@{\extracolsep{\fill}}lrrrrr@{}}
\toprule
& \multicolumn{3}{c}{Pooled embedding} & \multicolumn{2}{c}{Errors (\%)}\\
\cmidrule(lr){2-4}\cmidrule(lr){5-6}
Channel & B & S & Gap & FPR & FNR\\
\midrule
Clean & 0.000 & 0.000 & 1.94 & 0.26 & 0.78\\
Room & 0.266 & 0.076 & 1.92 & 23.80 & 0.46\\
EnCodec 6 & 1.289 & 0.097 & 0.32 & 88.48 & 0.00\\
EnCodec 12 & 0.427 & 0.080 & 1.73 & 35.81 & 0.00\\
EnCodec 24 & 0.183 & 0.066 & 1.87 & 14.45 & 0.00\\
DAC 6 & 0.026 & 0.022 & 1.93 & 2.67 & 0.46\\
DAC 3 & 1.473 & 0.099 & 0.14 & 93.85 & 0.00\\
\bottomrule
\end{tabular*}
\end{table}

\textit{What moves in representation space?}
For each recording we measure the cosine distance between its original and distorted representations, then average within each class. We do this first for the mean of valid encoder frames and again for the learned utterance embedding. Since the two spaces have different geometries, we compare channels within each space.

For genuine speech, room reverberation displaces the K8 frame mean slightly more than EnCodec at 6~kb/s. After pooling, the ordering reverses sharply (Table~\ref{tab:drift}). With EnCodec at 6~kb/s, the frame-mean centroid distance changes from 0.047 to 0.049, while the pooled distance falls from 1.94 to 0.32 (supplement, Sec.~5.5). Most of the movement is on the genuine side. Because both comparisons evaluate the same utterances, a shift in class composition is ruled out. By contrast, the same model under DAC at 6~kb/s keeps both classes near their original positions. Reducing the DAC bitrate produces the asymmetric movement again. The same codec can thus preserve or severely reduce class separation depending on its rate.

\textit{What can change when the encoder is frozen?}
A training control helps locate the difference. We compare K8 heads trained on clean speech and on the mixed augmentations. Their encoder features are identical. Under EnCodec at 6~kb/s, the head trained with augmentation retains a wider gap between the pooled centroids and more than halves EER. Yet it raises more false alarms at its own development threshold (Table~S16). Thus, training augmentation can substantially alter how the head exploits a fixed representation, although this single comparison does not isolate the contribution of each individual augmentation.

\textit{Which false alarms disappear with depth?}
Under EnCodec at 6~kb/s, K12 shows less genuine embedding drift than K8 and retains a larger gap between class centroids (Table~S17). To see whether it protects individual recordings, we pair decisions by utterance. Of the false alarms made by K8, K12 avoids about 40\% (95\% CI: $[33\%, 47\%]$). The rest are shared (Table~S18). Conversely, K12 flags about 6\% of the genuine recordings that K8 accepted. Even the deeper model still flags over half of the genuine recordings. A reduction in EER alone would obscure the extent of this shared failure.

\subsection{What can a new threshold recover?}
\begin{table}[t]
\centering
\caption{K12 minus K6 (pp) under EnCodec. Parentheses give pointwise 95\% paired CIs. FPR and FNR use each detector's development threshold. TPR$_1$ is the highest detection rate attainable on each test ROC at FPR $\leq1\%$.}
\label{tab:rates}
\begin{tabular*}{\columnwidth}{@{\extracolsep{\fill}}lrr@{}}
\toprule
Measure & 6~kb/s & 12~kb/s\\
\midrule
EER & $-13.12\;(-15.97, -10.22)$ & $1.86\;(0.69, 3.11)$\\
FPR & $-42.51\;(-49.16, -35.53)$ & $-24.51\;(-29.74, -19.75)$\\
FNR & $0.03\;(0.00, 0.11)$ & $0.20\;(0.04, 0.39)$\\
TPR$_1$ & $21.71\;(15.74, 30.12)$ & $-2.31\;(-21.55, 38.98)$\\
\bottomrule
\end{tabular*}
\end{table}
For K8 under EnCodec at 6~kb/s, genuine scores move toward the spoof distribution while median spoof scores change little (Fig.~\ref{fig:margins}). This asymmetry is visible within individual recordings. In every run, more than four-fifths of the genuine utterances move from the accepted side of the threshold to the spoof side, with no reverse crossings. The detector catches all spoofs in this condition, but it also flags most genuine recordings.

To separate threshold mismatch from lost discrimination, we use test labels to find the highest TPR attainable at an FPR of at most 1\%. This serves as a diagnostic upper bound on the observed ROC and is not used in the transferred decision rule.

At the highest EnCodec bitrate (24~kb/s), K8 still flags roughly one genuine recording in seven (14.5\%) at its original threshold, yet a threshold chosen on that channel could detect over 98\% of spoofs within the 1\% false alarm budget. At 6~kb/s even this favorable diagnostic recovers less than 5\% (Fig.~\ref{fig:rates}c). A high false alarm rate at the original cutoff can therefore coexist with nearly intact discrimination. At the lower rate, moving the boundary cannot separate the overlapping tails.

\textit{The decision rule changes the choice of depth.}
Table~\ref{tab:rates} compares the same two encoders on either side of the reversal. At 12~kb/s, K6 has a lower EER than K12 but raises more than twice as many false alarms at their respective development thresholds. Both miss very few spoofs. Raising the bitrate moves the depth difference in EER by 14.97~pp $[12.06, 17.48]$, enough to change its sign. The corresponding difference in false alarms also narrows, yet it remains in favor of the deeper detector in every run (Table~S13).

There is an important limit to that advantage. If both detectors can set a threshold on the target channel, their attainable detection rates at 12~kb/s differ little on average and the interval is wide. The evidence supports a more reliable transferred threshold for the deeper detector on genuine speech. It gives weaker guidance on depth, however, when labeled target speech is available.

\textit{Does the distinction extend beyond the paired test?}
On the held-out FoR split, K6 achieves the lowest mean EER among the repeated configurations, yet at the development threshold it flags over half the genuine speech on average. K12 flags very little genuine speech but misses more than a quarter of the spoofs (Table~S6). A low false alarm rate viewed in isolation would hide this second failure. Because FoR differs across multiple acoustic and speaker factors simultaneously, this observation extends the concern about threshold transfer without isolating the effect of coding.

\section{Discussion and conclusion}
For a detector that already uses WavLM, a short prefix with attentive pooling offers a substantial reduction in inference cost. The harder choice is how far to truncate. On DF21, additional temporal modeling in the head or additional blocks in the encoder can improve detection at low false alarm rates even when neither improves mean EER. On coded speech, the benefit of depth can change sign without changing the codec itself.

These observations suggest a practical protocol for choosing encoder depth. Retain candidates on the measured cost frontier, then compare their decisions on paired versions of the same speech under the expected channels. Include a deeper reference even if a shorter model outperforms it on the original recordings. A channel-specific ROC indicates whether a new threshold could help. The original threshold reveals the balance of false alarms and misses before any adjustment.

Our findings also have several limitations. Because frame averaging can conceal local changes preserved by attentive pooling, and because each separately trained head may respond differently to the same distortion, our evidence cannot pinpoint the exact acoustic cue responsible for the shift or attribute protection to a single Transformer block. Finally, while the held-out evaluation tests a new population, replicating this depth-by-codec interaction across additional corpora and pretrained encoders remains an important direction for future work.

% Include the authors' disclosure only when its text has been defined.
\ifdefined\aistatement
\begin{acknowledgments}
\aistatement
\end{acknowledgments}
\fi

\IEEEtriggeratref{10}
\bibliographystyle{IEEEtran}
\bibliography{refs}
\end{document}

\maketitle
\section{Computation and external validation}
K denotes a frozen prefix with attentive pooling. E8 uses the K8 ECAPA configuration. C8 uses K8 pooling trained on clean speech. We use LA19 development speech to select checkpoints and set thresholds. The depth sweep and the choice of comparisons were exploratory.

\begin{table}[!ht]
\centering
\caption{Pooling, seed 1234. M denotes total parameters in millions. Peak is allocated MiB and $t$ is median ms per five-second clip with no other GPU process observed. The last three columns give EER (\%).}
\label{tab:depth}
\begin{tabular*}{\columnwidth}{@{\extracolsep{\fill}}lrrrrrr@{}}
\toprule
Depth & M & Peak & $t$ & LA21 & DF21 & LSV\\
\midrule
K1 & 26.43 & 207 & 7.09 & 9.81 & 18.20 & 42.57\\
K2 & 39.03 & 255 & 7.75 & 6.92 & 14.39 & 25.10\\
K3 & 51.63 & 304 & 8.32 & 5.64 & 10.98 & 13.08\\
K4 & 64.22 & 352 & 9.01 & 5.95 & 9.48 & 8.73\\
K5 & 76.82 & 400 & 9.57 & 4.01 & 6.39 & 4.08\\
K6 & 89.42 & 448 & 10.18 & 3.23 & 5.31 & 3.77\\
K8 & 114.61 & 545 & 11.58 & 2.56 & 4.15 & 3.77\\
K10 & 139.80 & 641 & 12.64 & 3.17 & 4.93 & 5.56\\
K12 & 165.00 & 737 & 14.00 & 3.91 & 4.82 & 7.75\\
K16 & 215.38 & 929 & 16.39 & 5.29 & 6.15 & 12.48\\
K24 & 316.16 & 1313 & 21.37 & 5.22 & 7.62 & 19.70\\
\bottomrule
\end{tabular*}
\end{table}

\begin{table}[!ht]
\centering
\caption{Forward latency in ms for one five-second clip. A denotes the isolated measurements in the paper and B the shared-device measurements. P95 is the 95th percentile.}
\label{tab:timing}
\begin{tabular*}{\columnwidth}{@{\extracolsep{\fill}}lrrrr@{}}
\toprule
Model & A median & A P95 & B median & B P95\\
\midrule
K1 & 7.09 & 7.36 & 26.37 & 28.76\\
K2 & 7.75 & 8.17 & 27.07 & 29.62\\
K3 & 8.32 & 8.62 & 27.61 & 30.23\\
K4 & 9.01 & 9.35 & 30.32 & 32.23\\
K5 & 9.57 & 9.98 & 30.86 & 31.58\\
K6 & 10.18 & 10.66 & 31.38 & 33.49\\
K8 & 11.58 & 11.98 & 35.12 & 36.91\\
K10 & 12.64 & 13.30 & 36.49 & 40.84\\
K12 & 14.00 & 14.77 & 39.83 & 41.79\\
K16 & 16.39 & 17.17 & 44.52 & 47.50\\
K24 & 21.37 & 22.58 & 53.92 & 57.07\\
\midrule
E8 & 16.22 & 17.30 & 39.63 & 44.46\\
\bottomrule
\end{tabular*}
\end{table}

\subsection{Measurement scope}
Both timing runs use an RTX 3090, CUDA synchronization, FP32, disabled TF32, 50 warm-ups and 200 timed passes per configuration. The detector receives device-resident synthetic waveforms with all samples valid. We exclude decoding, data loading and host transfers. During run A, process monitoring detected no other CUDA compute process on the device. We checked before launch and at roughly two-second intervals during each benchmark. Run B shared its device with other processes. The main paper uses run A throughout. Profiles cover one, three, five and ten seconds at batch sizes one and eight. All detection results retain the five-second limit. The full timing grids in the accompanying data include both batches and every input duration. Peak memory is the maximum allocation reported by the tensor framework.
\begin{table}[!ht]
\centering
\caption{LA19 EER (\%) on 71,237 trials per row. The first four columns of results average three seeds. C8 is the clean-only pooling run (seed 1234). Rates are in kb/s.}
\label{tab:source}
\begin{tabular*}{\columnwidth}{@{\extracolsep{\fill}}lrrrrr@{}}
\toprule
Condition & K6 & K8 & K12 & E8 & C8\\
\midrule
Clean & 0.25 & 0.31 & 0.87 & 0.42 & 0.76\\
Noise 10 dB & 0.86 & 1.18 & 2.14 & 1.04 & 8.37\\
MP3 64 & 0.29 & 0.45 & 1.31 & 0.44 & 1.06\\
Delete 40 ms & 0.37 & 0.46 & 0.94 & 0.53 & 2.21\\
\midrule
Noise $-5$ dB & 5.36 & 6.53 & 8.29 & 6.93 & 21.41\\
Noise 15 dB & 0.54 & 0.75 & 1.55 & 0.73 & 5.49\\
Noise 25 dB & 0.37 & 0.47 & 1.21 & 0.52 & 2.42\\
MP3 128 & 0.29 & 0.46 & 1.27 & 0.42 & 1.07\\
AAC 32 & 0.50 & 0.73 & 1.90 & 0.78 & 4.77\\
Opus 32 & 0.32 & 0.46 & 1.22 & 0.46 & 0.87\\
Mute 40 ms & 0.46 & 0.43 & 1.02 & 0.84 & 1.56\\
\bottomrule
\end{tabular*}
\end{table}

\subsection{Protocol checks}
The LA19 source evaluation in Table~\ref{tab:source} uses each utterance once per row. The four settings above the divider match the development conditions. The seven remaining settings were excluded from training. Deletion removes a contiguous segment. Muting replaces that segment with zeros. EER is recomputed for each condition. Averaging EERs assigns each condition equal weight.

\begin{table}[!ht]
\centering
\caption{LA21 mean EER (\%) by official codec label. Rows describe different recordings and cannot be interpreted as paired interventions.}
\label{tab:channels}
\begin{tabular*}{\columnwidth}{@{\extracolsep{\fill}}lrrrrr@{}}
\toprule
Label & Trials & K6 & K8 & K12 & E8\\
\midrule
none & 19,421 & 0.31 & 0.35 & 0.93 & 0.44\\
alaw & 19,436 & 0.58 & 0.88 & 1.32 & 0.87\\
ulaw & 23,520 & 0.62 & 0.90 & 1.44 & 0.93\\
gsm & 23,520 & 1.96 & 2.07 & 3.55 & 2.39\\
g722 & 19,375 & 0.81 & 0.87 & 1.76 & 0.88\\
pstn & 19,384 & 3.22 & 2.43 & 4.58 & 3.62\\
opus & 23,520 & 1.33 & 1.64 & 2.25 & 1.41\\
\bottomrule
\end{tabular*}
\end{table}

LA21 reports channel labels for different trials. The K8 pooling mean fixed FPR is 0.15\% for \texttt{none}, 24.34\% for \texttt{gsm} and 66.53\% for \texttt{pstn}. K12 gives 0.09, 15.37 and 48.90\%, respectively. The pooled ROC uses one ordering across labels. Its EER can exceed each within-label EER if score ranges shift. Per-channel EERs alone cannot diagnose this problem.

\section{Seeds and cutoffs}
\begin{table}[!ht]
\centering
\caption{Per-seed EER (\%) on the three exploratory transfer sets and the independently scored FoR test split.}
\label{tab:seed}
\begin{tabular*}{\columnwidth}{@{\extracolsep{\fill}}lrrrrr@{}}
\toprule
Head & Seed & LA21 & DF21 & LSV & FoR\\
\midrule
K6 & 1234 & 3.23 & 5.31 & 3.77 & 5.74\\
 & 2345 & 3.98 & 4.78 & 3.01 & 4.30\\
 & 3456 & 3.18 & 5.04 & 3.41 & 4.68\\
\midrule
K8 & 1234 & 2.56 & 4.15 & 3.77 & 6.58\\
 & 2345 & 4.74 & 4.51 & 3.48 & 4.20\\
 & 3456 & 2.88 & 4.75 & 3.22 & 5.61\\
\midrule
K12 & 1234 & 3.91 & 4.82 & 7.75 & 5.36\\
 & 2345 & 5.09 & 5.54 & 8.13 & 4.28\\
 & 3456 & 7.01 & 5.33 & 8.33 & 7.55\\
\midrule
E8 & 1234 & 3.70 & 5.00 & 5.67 & 4.77\\
 & 2345 & 3.39 & 4.53 & 5.94 & 13.50\\
 & 3456 & 2.69 & 5.47 & 4.86 & 10.30\\
\bottomrule
\end{tabular*}
\end{table}

\begin{table}[!ht]
\centering
\caption{FoR at fixed development cutoffs. Seed columns give FPR (\%). The last columns give mean and maximum false negative rate (FNR, \%) across seeds.}
\label{tab:forrates}
\begin{tabular*}{\columnwidth}{@{\extracolsep{\fill}}lrrrrr@{}}
\toprule
Head & 1234 & 2345 & 3456 & FNR & Max FNR\\
\midrule
K6 & 75.75 & 32.24 & 59.50 & 0.14 & 0.30\\
K8 & 44.74 & 2.61 & 78.49 & 2.15 & 6.29\\
K12 & 2.08 & 2.52 & 0.35 & 28.62 & 55.02\\
E8 & 26.46 & 63.25 & 71.47 & 0.52 & 1.35\\
\bottomrule
\end{tabular*}
\end{table}

The development pool contains four scores per utterance. For $n$ bona fide scores sorted in descending order, let $j=\lfloor0.01n\rfloor+1$. We set the cutoff to the next floating-point value above score $j$ and classify ties at the cutoff as spoof. This ensures a bona fide error fraction at most 0.01 even when the scores retain ties. A separate cutoff is computed for each fitted model.

The FoR testing split is evaluated once per checkpoint. Its 4,634 distinct waveforms pass the 400-sample minimum. Before scoring, we checked hashes of mono 16~kHz audio and peak-normalized 16-bit versions against 50,224 LA19 train and development files. No exact matches were removed. We made no near-duplicate or speaker-disjointness claim.

\section{Paired perturbations}
\begin{figure*}[t]
\centering
\includegraphics[width=.94\textwidth]{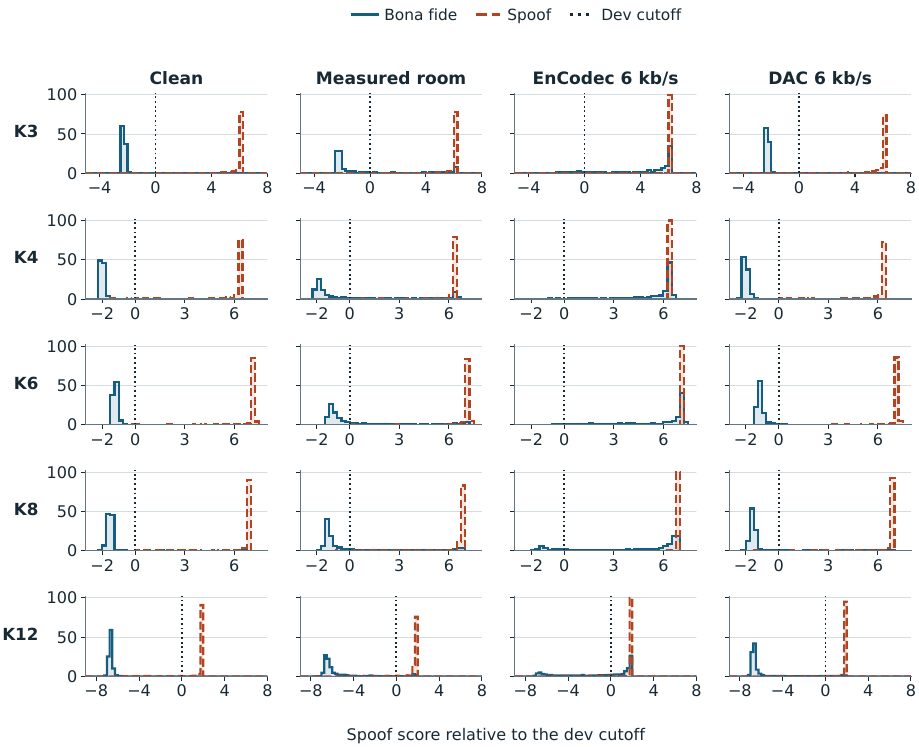}
\caption{Class-normalized score histograms for pooling at seed 1234. Blue solid curves show bona fide recordings and red dashed curves show spoofs. The vertical coordinate is the percentage of the class in a bin of width 0.25. Scores are centered on each model's development cutoff. The horizontal range varies by row. Moving right across zero triggers a spoof decision.}
\label{fig:all}
\end{figure*}

\begin{table}[!ht]
\centering
\caption{Paired panel EER (\%) for 2,048 trials. Room without a decay target denotes measured responses. Other room rows use simulations. C8 has one seed.}
\label{tab:panel}
\begin{tabular*}{\columnwidth}{@{\extracolsep{\fill}}lrrrrr@{}}
\toprule
Channel & K6 & K8 & K12 & E8 & C8\\
\midrule
Clean & 0.33 & 0.29 & 1.17 & 0.29 & 0.29\\
Room & 7.49 & 7.78 & 5.92 & 12.50 & 12.89\\
Band & 0.98 & 0.88 & 1.27 & 0.88 & 3.12\\
Resample & 0.33 & 0.33 & 1.43 & 0.33 & 0.39\\
\midrule
MP3 32 & 0.52 & 0.78 & 2.31 & 0.65 & 1.76\\
AAC 32 & 0.49 & 0.68 & 2.12 & 0.62 & 5.57\\
Opus 32 & 0.39 & 0.52 & 1.60 & 0.42 & 0.78\\
\midrule
EnCodec 3 & 61.26 & 46.16 & 31.80 & 53.52 & 55.96\\
EnCodec 6 & 21.48 & 10.77 & 8.37 & 14.10 & 22.95\\
EnCodec 12 & 1.46 & 1.76 & 3.32 & 1.92 & 3.52\\
EnCodec 24 & 0.65 & 1.20 & 2.67 & 1.07 & 2.54\\
\midrule
DAC 3 & 23.93 & 25.88 & 20.54 & 16.15 & 32.52\\
DAC 6 & 0.55 & 1.07 & 2.73 & 0.85 & 2.25\\
\midrule
Room 0.25 s & 7.49 & 8.72 & 5.96 & 15.04 & 11.72\\
Room 0.55 s & 23.70 & 29.82 & 17.29 & 36.72 & 24.90\\
Room 1.00 s & 33.04 & 37.47 & 27.67 & 43.46 & 39.36\\
\bottomrule
\end{tabular*}
\end{table}

\subsection{Rendering}
The script takes the official LA19 evaluation key and reproduces the trial order and measured-room assignment. All branches start from the same clean clip. We align measured room impulse responses at the largest tap and restore input RMS after convolution. The band condition uses a 300--3,400~Hz passband and an 8~kHz intermediate sample rate. Polyphase resampling supplies the 16--24--16~kHz control. EnCodec uses the same two rate conversions with the mono 24~kHz codec in between. For the 16~kHz DAC model, six or twelve codebooks of 1,024 entries at 50 frames/s yield nominal payloads of 3 or 6~kb/s before overhead. We append one stride (320 zero samples) before encoding and crop decoded output back to its original valid length.

For synthetic reverberation we use eight fixed source--receiver geometries, one per room assignment, with the image method in \texttt{rir-generator} 0.3.0. After alignment to the direct arrival, we fit a line to the backward-integrated energy decay from $-5$ to $-25$~dB and extrapolate to 60~dB. Measured ranges for targets 0.25, 0.55 and 1.00~s are 0.232--0.274, 0.514--0.564 and 0.987--1.092~s. Geometry and measured decay are supplied separately.

\begin{table}[!ht]
\centering
\caption{EnCodec 6 kb/s. EER (\%) by seed, mean fixed FPR (\%) and mean of the three median bona fide score shifts ($\Delta s$).}
\label{tab:spike}
\begin{tabular*}{\columnwidth}{@{\extracolsep{\fill}}lrrrrr@{}}
\toprule
Depth & 1234 & 2345 & 3456 & FPR & $\Delta s$\\
\midrule
K3 & 8.01 & 13.57 & 12.50 & 87.79 & 8.00\\
K4 & 36.13 & 23.05 & 27.64 & 96.52 & 8.20\\
K5 & 9.08 & 53.71 & 5.18 & 98.67 & 8.01\\
K6 & 15.43 & 23.24 & 25.78 & 96.39 & 8.10\\
K8 & 8.50 & 8.11 & 15.72 & 88.48 & 7.78\\
K12 & 10.94 & 5.57 & 8.59 & 53.87 & 6.36\\
\bottomrule
\end{tabular*}
\end{table}

\begin{table}[!ht]
\centering
\caption{Paired depth interactions (pp). Each row subtracts the depth gap in the named reference channel from the gap for EnCodec. Both codecs use 6 kb/s. Limits are pointwise.}
\label{tab:effects}
\begin{tabular*}{\columnwidth}{@{\extracolsep{\fill}}lrrrr@{}}
\toprule
Depths & Reference & Mean & 2.5\% & 97.5\%\\
\midrule
6 vs. 3 & Room & 14.97 & 11.52 & 18.93\\
12 vs. 6 & Room & -11.56 & -14.24 & -8.93\\
12 vs. 6 & DAC & -15.30 & -18.06 & -12.29\\
8 vs. 6 & Room & -11.00 & -13.69 & -8.40\\
8 vs. 6 & DAC & -11.23 & -13.82 & -8.47\\
12 vs. 8 & Room & -0.55 & -2.26 & 1.31\\
12 vs. 8 & DAC & -4.07 & -5.57 & -2.19\\
\bottomrule
\end{tabular*}
\end{table}

\section{Robustness checks}
\subsection{Sampling uncertainty}
For each draw we sample 67 speaker labels with replacement on the matched panel. A common vector of speaker multiplicities applies to every model, seed and condition in the contrast. We interpolate EER within each weighted sample, take the indicated differences and average those differences across seeds. We report the 2.5th and 97.5th percentiles of 2,000 draws. For example, the K12 versus K8 interaction between EnCodec and DAC has a negative mean but takes values of $+0.78$, $-2.83$ and $-10.16$~pp. A conditional interval can exclude zero even when a training run reverses the effect.

\begin{table}[!ht]
\centering
\caption{Mean K12 minus K6 EER (pp) at 6 kb/s. The first pair retains only spoofs from the named attack. The second pair omits them. Both use all 1,024 bona fide trials. E and D denote EnCodec and DAC.}
\label{tab:attack}
\begin{tabular*}{\columnwidth}{@{\extracolsep{\fill}}lrrrr@{}}
\toprule
Attack & Only E & Only D & Omit E & Omit D\\
\midrule
A07 & -13.90 & 0.62 & -13.00 & 2.29\\
A08 & -12.83 & 1.20 & -13.06 & 2.25\\
A09 & -17.29 & 0.23 & -12.96 & 2.29\\
A10 & -9.99 & 3.87 & -13.40 & 1.35\\
A11 & -13.16 & 2.86 & -13.05 & 2.12\\
A12 & -14.98 & 0.29 & -12.92 & 2.29\\
A13 & -12.73 & 0.39 & -13.09 & 2.29\\
A14 & -13.82 & 0.71 & -13.09 & 2.29\\
A15 & -13.09 & 0.91 & -13.07 & 2.29\\
A16 & -12.71 & -0.03 & -13.08 & 2.29\\
A17 & -11.81 & 0.66 & -13.03 & 2.30\\
A18 & -13.21 & 3.60 & -12.98 & 1.80\\
A19 & -13.41 & 1.64 & -12.92 & 2.25\\
\bottomrule
\end{tabular*}
\end{table}

\subsection{Attack composition}
Each attack contributes 78 or 79 spoofs. All 13 single-attack EnCodec gaps favor K12 over K6. For DAC, 12 favor K6. The remaining attack, A16, has a gap of $-0.03$~pp. The leave-one-out comparisons retain the same signs for every omission. These results check sensitivity to attack mixture, with all bona fide recordings reused.

\begin{table}[!ht]
\centering
\caption{Paired cosine drift of the penultimate 448-dimensional representation, averaged over three runs. Gap denotes the cosine distance between class centroids.}
\label{tab:features}
\begin{tabular*}{\columnwidth}{@{\extracolsep{\fill}}lrrrr@{}}
\toprule
Condition & Depth & Bona fide & Spoof & Gap\\
\midrule
Clean & K6 & 0.000 & 0.000 & 1.065\\
 & K8 & 0.000 & 0.000 & 1.065\\
 & K12 & 0.000 & 0.000 & 1.053\\
\midrule
Room & K6 & 0.171 & 0.056 & 1.008\\
 & K8 & 0.178 & 0.053 & 0.981\\
 & K12 & 0.105 & 0.071 & 1.012\\
\midrule
EnCodec 6 & K6 & 0.892 & 0.079 & 0.166\\
 & K8 & 0.833 & 0.068 & 0.178\\
 & K12 & 0.622 & 0.067 & 0.382\\
\midrule
DAC 6 & K6 & 0.003 & 0.024 & 1.080\\
 & K8 & 0.013 & 0.023 & 1.080\\
 & K12 & 0.039 & 0.026 & 1.055\\
\midrule
DAC 3 & K6 & 0.918 & 0.078 & 0.124\\
 & K8 & 0.932 & 0.070 & 0.082\\
 & K12 & 0.769 & 0.068 & 0.182\\
\bottomrule
\end{tabular*}
\end{table}

\subsection{Representations and scores}
The penultimate representation precedes the two-logit output. We average embeddings by class within each fitted detector before measuring cosine distance between centroids.

Figure~\ref{fig:all} shows how genuine speech crosses the threshold after coding. For K8 under EnCodec at 6~kb/s, 836, 962 and 912 of the 1,024 genuine clips cross from below the threshold to at or above it. None crosses in the opposite direction. Score shifts in Table~\ref{tab:spike} use the median within-utterance difference between coded and clean scores for each seed, averaged across seeds. We compute the shift before taking the median to preserve the pairing.
\begin{table}[!ht]
\centering
\caption{K8 pooling on paired recordings. The first three columns report mean EER, fixed FPR and fixed FNR (\%). The final column is the best attainable TPR (\%) at FPR $\leq1\%$ on each test ROC.}
\label{tab:cutoff}
\begin{tabular*}{\columnwidth}{@{\extracolsep{\fill}}lrrrr@{}}
\toprule
Channel & EER & FPR & FNR & TPR$_{1}$\\
\midrule
Clean & 0.29 & 0.26 & 0.78 & 99.93\\
Room & 7.78 & 23.80 & 0.46 & 28.65\\
Resample & 0.33 & 0.29 & 0.59 & 99.90\\
EnCodec 3 & 46.16 & 100.00 & 0.00 & 0.07\\
EnCodec 6 & 10.77 & 88.48 & 0.00 & 4.85\\
EnCodec 12 & 1.76 & 35.81 & 0.00 & 75.94\\
EnCodec 24 & 1.20 & 14.45 & 0.00 & 98.47\\
DAC 3 & 25.88 & 93.85 & 0.00 & 0.16\\
DAC 6 & 1.07 & 2.67 & 0.46 & 98.67\\
Room 0.25 s & 8.72 & 62.96 & 0.00 & 4.56\\
Room 0.55 s & 29.82 & 99.51 & 0.00 & 0.88\\
Room 1.00 s & 37.47 & 100.00 & 0.00 & 2.12\\
\bottomrule
\end{tabular*}
\end{table}

\subsection{Operating region and head choice}
Under EnCodec at 3~kb/s, K8 labels all clips as spoofs at its development cutoff. At 1\% FPR or below, mean attainable TPR is only 0.07\% (Table~\ref{tab:cutoff}).
\begin{table}[!ht]
\centering
\caption{Paired comparisons by training seed (\%). Subscripts denote WavLM depth. Rates are in kb/s. Each detector retains its own development cutoff for FPR across all channels.}
\label{tab:depthrate}
\begin{tabular*}{\columnwidth}{@{\extracolsep{\fill}}lrrrrr@{}}
\toprule
Channel & Seed & EER$_6$ & EER$_{12}$ & FPR$_6$ & FPR$_{12}$\\
\midrule
DAC 6 & 1234 & 0.68 & 2.64 & 1.86 & 4.79\\
 & 2345 & 0.39 & 2.05 & 0.78 & 2.64\\
 & 3456 & 0.59 & 3.52 & 0.98 & 2.44\\
\midrule
EnCodec 6 & 1234 & 15.43 & 10.94 & 96.88 & 55.96\\
 & 2345 & 23.24 & 5.57 & 94.82 & 57.62\\
 & 3456 & 25.78 & 8.59 & 97.46 & 48.05\\
\midrule
EnCodec 12 & 1234 & 0.98 & 3.22 & 42.19 & 17.29\\
 & 2345 & 1.07 & 2.73 & 36.62 & 19.43\\
 & 3456 & 2.34 & 4.00 & 45.41 & 13.96\\
\bottomrule
\end{tabular*}
\end{table}

Table~\ref{tab:depthrate} compares the same two depths at three coding settings. Raising the EnCodec rate from 6 to 12~kb/s reverses the EER ordering in each run. K12 has fewer false positives at both rates. The comparisons are exploratory.

For K8 on DF21, 1\% FPR permits 148 false alarms among 14,869 genuine utterances. With seeds 1234, 2345 and 3456, pooling places 209, 91 and 390 genuine scores above the median spoof score, compared with 72, 64 and 44 for ECAPA. 

\begin{table}[!ht]
\centering
\caption{Archived K6 head comparison on DF21 (\%). FPR and FNR use frozen cutoffs. The last column averages the empirical TPR over 0--1\% FPR.}
\label{tab:sixheads}
\begin{tabular*}{\columnwidth}{@{\extracolsep{\fill}}lrrrrr@{}}
\toprule
Seed & Head & EER & FPR & FNR & Mean TPR\\
\midrule
1234 & Pool & 5.31 & 27.16 & 0.29 & 8.21\\
1234 & ECAPA & 5.77 & 28.11 & 0.53 & 56.70\\
2345 & Pool & 4.78 & 23.56 & 0.25 & 13.76\\
2345 & ECAPA & 6.14 & 31.26 & 0.38 & 23.73\\
3456 & Pool & 5.04 & 28.18 & 0.29 & 36.07\\
3456 & ECAPA & 7.91 & 32.04 & 0.37 & 51.42\\
\bottomrule
\end{tabular*}
\end{table}

In the separate K6 comparison (Table~\ref{tab:sixheads}), ECAPA has higher EER and higher mean low-FPR TPR in every run. These archived ECAPA models were excluded from FoR.
\begin{table}[!ht]
\centering
\caption{Published EERs (\%) by original protocol. References follow the main paper. We list best runs for [6, 8]. Dashes mark omissions. ALLM4ADD freezes or tunes the audio encoder and uses language model LoRA on the full LA19 training split.}
\label{tab:published}
\begin{tabular*}{\columnwidth}{@{\extracolsep{\fill}}lrrr@{}}
\toprule
System & LA19 & LA21 & DF21\\
\midrule
AASIST-L [6] & 0.99 & -- & --\\
AASIST [6] & 0.83 & -- & --\\
Rawformer-S, fixed [7] & 1.24 & 5.11 & --\\
SE-Rawformer, fixed [7] & 1.05 & 4.98 & --\\
SE-Rawformer, variable [7] & 0.59 & 4.53 & --\\
\midrule
\multicolumn{4}{@{}l}{\textit{ALLM4ADD~[28]}}\\
Qwen-Audio, frozen & 1.78 & -- & --\\
Qwen-Audio-Chat, frozen & 1.30 & -- & --\\
Qwen-Audio, tuned & 1.29 & -- & --\\
Qwen-Audio-Chat, tuned & 0.41 & -- & --\\
\midrule
RawNet2 (B04)~[21] & -- & 9.50 & 22.38\\
AASIST, sinc front end [8] & -- & -- & 21.06\\
wav2vec 2.0 + AASIST [8] & -- & -- & 2.85\\
Wu et al.~[29] & 0.06 & 0.56 & 1.89\\
\bottomrule
\end{tabular*}
\end{table}

\subsection{Scope of comparisons}
Table~\ref{tab:published} lists individual AASIST systems and the one-dimensional positional encoding variants of Rawformer. The latter combine LA19 training and development data. Wu et al.\ use XLS-R with a different classifier. These protocols differ from the matched WavLM comparisons in the main paper.

The two fine-tuned systems in Sec.~5.1 of the main paper use AASIST~[8] and Conformer~[30] back ends with TorchAudio XLS-R 300M. We update all encoder weights at a peak learning rate of $10^{-6}$ and repeat short waveforms to fill each window. WavLM uses zero padding and frame masks. The MHFA control adapts the method in~[20] with separate learned mixtures of the retained blocks for keys and values. These variants provide system comparisons under different training budgets.
\begin{figure*}[t]
\centering
\includegraphics[width=.96\textwidth]{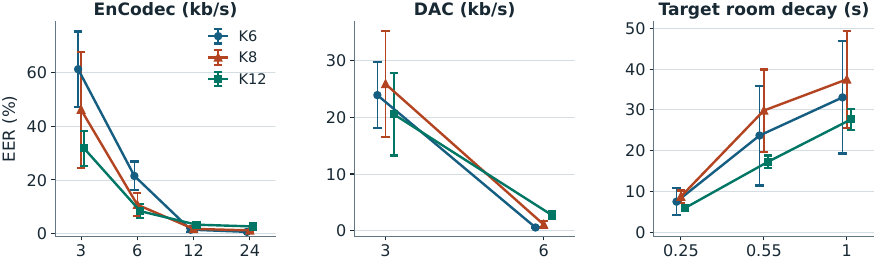}
\caption{Effects of bitrate and target reverberation time on paired utterances. Dots denote mean EER and bars denote one sample standard deviation across fits. Horizontal offsets separate the models.}
\label{fig:rates}
\end{figure*}

\section{Implementation details}
\subsection{Inputs and selection}
The LA19 splits contain 25,380 training and 24,844 development recordings. We take at most five seconds of 16~kHz mono audio and standardize only valid samples. We train the mixed heads on clean audio, speech with FSD50K noise at 0, 5, 10 or 20~dB SNR, MP3 at 32, 64 or 96~kb/s, or a contiguous deletion of 20, 40 or 80~ms. Training and evaluation noise files are disjoint. The development conditions use clean audio, 10~dB noise, 64~kb/s MP3 and 40~ms deletion. Lower clean EER and then earlier epoch break ties. We recompute scores in FP32 before setting the cutoff.

\subsection{Frozen encoder and learned head}
The WavLM convolution, projection, positional preprocessing and retained blocks all run in evaluation mode. A layer normalization, linear projection and GELU map each 1,024-dimensional frame to 256 channels. A pointwise network takes the projected frame together with the utterance mean and standard deviation. It uses 128 hidden channels, SiLU and batch normalization. A masked temporal softmax produces $\alpha_{tj}$ for each valid time $t$ and feature $j$. For projected features $z_{tj}$ we compute
\begin{equation}
 \mu_j=\sum_t\alpha_{tj}z_{tj},\qquad
 \sigma_j^2=\max\Big(10^{-6},\sum_t\alpha_{tj}z_{tj}^2-\mu_j^2\Big).
\end{equation}
We normalize the concatenated moments $[\mu,\sigma]$ and project them to a 320-dimensional embedding. The classifier uses layer normalization, a 448-unit GELU layer, dropout of 0.25 and two logits. The ECAPA variant uses 640 channels and retains the same embedding and classifier dimensions.

\subsection{Optimization}
We train for 30 epochs with AdamW, weight decay $10^{-4}$, gradient norm clipping at 5, inverse-frequency weighted cross-entropy and label smoothing of 0.03. Four batches of eight form one update. After 500 warm-up steps a cosine schedule reduces the learning rate to a tenth of its peak. Peak rates are $3\times10^{-4}$ for pooling and $10^{-4}$ for ECAPA. The primary depth sweep and the clean-only control use seed 1234. K3--K5 replications cover the original eleven conditions. The test files comprise 148,176 LA21 trials, 533,928 DF21 trials and 92,407 LSV recordings. LSV is a collection-level check.

\begin{table}[!ht]
\centering
\caption{K8 on EnCodec at 6 kb/s (seed 1234). Drift refers to the genuine frame mean and gap to pooled class centroids. Error rates are percentages at equal error or at the respective development cutoffs.}
\label{tab:control}
\begin{tabular*}{\columnwidth}{@{\extracolsep{\fill}}lrrrrr@{}}
\toprule
Training & Drift & Gap & EER & FPR & FNR\\
\midrule
Clean & 0.0278 & 0.147 & 22.95 & 64.16 & 0.00\\
Mixed & 0.0278 & 0.368 & 8.50 & 81.93 & 0.00\\
\bottomrule
\end{tabular*}
\end{table}

\subsection{Effect of augmentation}
The mixed and clean-only heads share the same frozen K8 features (Table~\ref{tab:control}). The two thresholds differ because the classifiers produce different score distributions. The EER advantage of mixed training under EnCodec reverses on FoR (6.58 vs.\ 2.15\%). On FoR the clean-only system raises no false alarms but misses 80.93\% of the spoofs at its original cutoff.

\begin{table}[!ht]
\centering
\caption{Drift and class separation across depths. Frame denotes genuine drift at the encoder frame mean. B and S are genuine and spoof drift after pooling. Gap is the pooled centroid distance. Rates are in kb/s.}
\label{tab:geometry}
\begin{tabular*}{\columnwidth}{@{\extracolsep{\fill}}lrrrrr@{}}
\toprule
Channel & Depth & Frame & B & S & Gap\\
\midrule
Clean & K6 & 0.000 & 0.000 & 0.000 & 1.961\\
 & K8 & 0.000 & 0.000 & 0.000 & 1.944\\
 & K12 & 0.000 & 0.000 & 0.000 & 1.931\\
\midrule
Room & K6 & 0.057 & 0.225 & 0.077 & 1.887\\
 & K8 & 0.033 & 0.266 & 0.076 & 1.917\\
 & K12 & 0.019 & 0.159 & 0.099 & 1.898\\
\midrule
EnCodec 6 & K6 & 0.047 & 1.304 & 0.111 & 0.300\\
 & K8 & 0.028 & 1.289 & 0.097 & 0.315\\
 & K12 & 0.019 & 0.970 & 0.091 & 0.620\\
\midrule
EnCodec 12 & K6 & 0.035 & 0.293 & 0.087 & 1.771\\
 & K8 & 0.020 & 0.427 & 0.080 & 1.732\\
 & K12 & 0.014 & 0.358 & 0.072 & 1.719\\
\midrule
DAC 6 & K6 & 0.007 & 0.006 & 0.021 & 1.947\\
 & K8 & 0.005 & 0.026 & 0.022 & 1.932\\
 & K12 & 0.004 & 0.056 & 0.025 & 1.907\\
\bottomrule
\end{tabular*}
\end{table}

\subsection{Cosine drift and class separation}
For each class $y$ and stage $h$, we compute the paired drift
\begin{equation}
 S_{K,c,y}(h)=\frac{1}{N_y}\sum_{i:y_i=y}
 [1-\cos(h_K(x_i),h_K(x_i^c))],
\end{equation}
where $x_i^c$ is the processed version of the original clip $x_i$. We compute the gap between the two class means within a fitted model and condition using the same cosine distance. Table~\ref{tab:geometry} follows these statistics across depths. At K8, the frame-mean centroid distance changes from 0.047 to 0.049 under EnCodec at 6~kb/s. Distances after pooling reflect a different representation space.

\subsection{Panel and population checks}
The paired set uses a deterministic hash ranking for genuine recordings and draws spoofs in rotation from attack-specific ranked lists. The panel is balanced by class for paired comparisons. The panel spans the A07--A19 attacks. In the external evaluations we retain the original class frequencies. We bootstrap LA21 by its 67 speaker tags and DF21 by its 93 source--speaker labels, sampling within each source. Scores at a common threshold are pooled before estimating a population rate. Intervals are pointwise and do not cover the selection of exploratory contrasts.
\section{Additional evidence on decision errors}
\begin{table}[!ht]
\centering
\caption{Overlap of false alarms under EnCodec on 1,024 genuine recordings per row. Columns indicate which detectors flag a recording as spoofed. Rate is in kb/s.}
\label{tab:pairedfp}
\begin{tabular*}{\columnwidth}{@{\extracolsep{\fill}}lrrrrr@{}}
\toprule
Rate & Seed & K8 only & K12 only & Both & Neither\\
\midrule
6 & 1234 & 282 & 16 & 557 & 169\\
 & 2345 & 377 & 3 & 587 & 57\\
 & 3456 & 426 & 3 & 489 & 106\\
\midrule
12 & 1234 & 127 & 37 & 140 & 720\\
 & 2345 & 305 & 13 & 186 & 520\\
 & 3456 & 223 & 24 & 119 & 658\\
\bottomrule
\end{tabular*}
\end{table}

\subsection{Paired errors and rate interactions}
For Table~\ref{tab:pairedfp} we pool counts over fits. Dividing K8-only alarms by all alarms from K8 measures the share avoided by K12. New false alarms instead use all genuine recordings accepted by K8 as denominator. The same speaker draw applies to the numerator and denominator across all fits. The three judgments for each recording thus stay together in all bootstrap samples.

For Table~6 and Sec.~5.5 of the main paper, we calculate the K12 minus K6 difference in each fit and average within a draw. We recompute the empirical ROC, grouping ties, for each draw and condition. The bitrate interaction subtracts the difference at 6~kb/s from that at 12~kb/s. Positive EER differences favor K6 and positive TPR differences favor K12. The data archive contains the aggregate bootstrap draws, the per-fit error counts and a guide to the accompanying files.
\begin{table}[!ht]
\centering
\caption{Exploratory matched results (\%, seed 1234). Room and DAC report EER. The last four columns refer to EnCodec. Both codecs use 6 kb/s. TPR$_1$ is diagnostic, with FPR limited to 1\%.}
\label{tab:sweep}
\begin{tabular*}{\columnwidth}{@{\extracolsep{\fill}}lrrrrrr@{}}
\toprule
Depth & Room & DAC & EER & FPR & FNR & TPR$_1$\\
\midrule
K1 & 12.60 & 3.81 & 7.62 & 23.73 & 4.00 & 83.98\\
K2 & 10.55 & 1.86 & 7.42 & 52.25 & 0.68 & 1.95\\
K3 & 12.79 & 1.37 & 8.01 & 86.33 & 0.00 & 47.75\\
K4 & 13.48 & 0.98 & 36.13 & 97.75 & 0.00 & 0.00\\
K5 & 11.62 & 0.49 & 9.08 & 98.63 & 0.00 & 3.32\\
K6 & 5.96 & 0.68 & 15.43 & 96.88 & 0.00 & 0.00\\
K8 & 6.93 & 0.98 & 8.50 & 81.93 & 0.00 & 0.68\\
K10 & 5.76 & 1.46 & 12.70 & 75.29 & 0.00 & 0.29\\
K12 & 5.66 & 2.64 & 10.94 & 55.96 & 0.00 & 1.66\\
K16 & 6.45 & 2.64 & 8.01 & 44.24 & 0.00 & 17.09\\
K24 & 11.23 & 4.10 & 12.89 & 28.32 & 0.29 & 1.86\\
\bottomrule
\end{tabular*}
\end{table}

\subsection{Beyond the repeated depths}
The full sweep (Table~\ref{tab:sweep}) reveals a nonmonotonic pattern. Under EnCodec, the shortest prefix has a particularly high attainable detection rate at low FPR, yet performs poorly on the DF21 evaluation set (Table~\ref{tab:depth}). The full encoder also yields fewer fixed-threshold false alarms than K8 in this run while having a higher EER. Each comparison therefore applies to the chosen depths, channel and metric.

\begin{table}[!ht]
\centering
\caption{K8 on DF21. Tail counts genuine scores above the spoof median, of which VCC18 denotes the VCC2018 subset. Detection rates (\%) use the FPR limit of 1\% (TPR$_1$) or the average up to that limit (Avg.).}
\label{tab:tail}
\begin{tabular*}{\columnwidth}{@{\extracolsep{\fill}}lrrrrr@{}}
\toprule
Head & Seed & Tail & VCC18 & TPR$_1$ & Avg.\\
\midrule
Pool & 1234 & 209 & 200 & 12.45 & 3.84\\
 & 2345 & 91 & 76 & 72.42 & 36.98\\
 & 3456 & 390 & 333 & 0.53 & 0.21\\
\midrule
ECAPA & 1234 & 72 & 69 & 79.92 & 45.79\\
 & 2345 & 64 & 59 & 83.59 & 51.17\\
 & 3456 & 44 & 44 & 85.49 & 59.63\\
\bottomrule
\end{tabular*}
\end{table}

\subsection{The tail of genuine scores}
Table~\ref{tab:tail} separates attainable detection at the boundary from its average over the low-FPR region. Let $T(u)$ denote the largest empirical TPR at FPR no greater than $u$, using fractions for both rates. For a cap $q=0.01$, we report $100T(q)$ and $100q^{-1}\int_0^q T(u)\,du$. We integrate the empirical step function with tied scores grouped. The diagnostic optimizes a threshold on labeled test data within each fit. Its average over fits cannot be interpreted as the performance of one transferred threshold.

The source breakdown matters because an overall class count can conceal concentration in one collection. Across both heads most genuine scores above the spoof median belong to VCC2018. No genuine score ties that median. The tail count helps explain the low recall of two pooling runs. Whether the same examples dominate other test populations remains open.